\documentclass[aps,pre,reprint,floatfix,balancelastpage,amsfonts,amsmath,amssymb]{revtex4-2}
\usepackage[pdftex]{graphicx}
\usepackage{hyperref}
\usepackage{flushend}

\begin{document}

\title{Percolation and electrical conductivity of fractal aggregates within the framework of a minimal model: Theoretical estimates and computer simulations}
\author{Yuri Yu. Tarasevich}
\email[Corresponding author: ]{tarasevich@asu-edu.ru}
\affiliation{Laboratory of Mathematical Modeling, Astrakhan Tatishchev State University, Astrakhan, Russia}
\date{\today}

\begin{abstract}
A minimal percolation model of identical, spherically symmetric fractal aggregates is presented. Each aggregate is characterized by a single structural parameter, namely the fractal dimension $d_f$ ($1\leqslant d_f<3$). Unlike deterministic continuum percolation models, the connections between aggregates are not specified by a hard threshold but are probabilistic. The probability of bond formation is determined by the minimum density along the line segment connecting the aggregate centers. The placement of new aggregates is governed by the same quantity: the probability of placing an aggregate near existing ones is automatically reduced, without invoking a hard excluded volume. Both the bond probability and the bond conductance are determined by this minimum inter-aggregate density: the former through a probabilistic connectivity function, the latter through the strength of an existing bond. When bond formation is deterministic and aggregate placement is independent, the model reduces to the classical percolation problem for penetrable spheres; in the general probabilistic formulation, however, it does not reduce to that problem and instead constitutes a broader class of random graphs with probabilistic bonds.
\end{abstract}

\maketitle

\section{Introduction\label{sec:intro}}
Fractal aggregates are widespread in both natural and technological systems. They are formed by certain bacteria, unicellular algae, and fungi~\cite{He2014}; dust---including cosmic dust, the raw material for celestial bodies---also tends to form aggregates~\cite{Tazaki2021,Tazaki2023}. Fractal aggregates are characteristic of soot~\cite{Yon2011,Wozniak2012}, snowflakes~\cite{Westbrook2004}, gels~\cite{Woignier2020,Pandit2024}, nanowires~\cite{Amit2023,Abomailek2025}, carbon nanotubes~\cite{Fogden2012,Wang2015} and composites (for instance, carbon black nanocomposites~\cite{EhrburgerDolle2000,Payandehpeyman2023,Boomhendi2026,Karaseva2026}). Furthermore, they arise during the aggregation of ultrafine particles in combustion products and sols (such as colloidal gold~\cite{Weitz1984} or colloidal silicon dioxide~\cite{Mroczka2012}), during the polymerization of fibrin in blood~\cite{Nzulumike2023}, through the thermal aggregation of proteins in food systems~\cite{Vreeker1992}, and via the flocculation of particles in river and coastal waters~\cite{Moruzzi2017}. The fractal dimensions of aggregates found in technical systems are approximately 1.5–2.5 (see Table~\ref{tab:fd}).
\begin{table}[!bth]
\caption{Fractal dimensions of certain aggregates.\label{tab:fd}}
\begin{ruledtabular}
\begin{tabular}{p{0.4\columnwidth} p{0.38\columnwidth} c}
System & $d_f$ & Ref. \\
\colrule
Carbon black  & $1.8-2.4$ & \cite{Jaeger2001} \\
 & $1.56\pm0.04;\;1.66\pm0.03$ & \cite{Wu2019} \\
 & $2.4$ & \cite{Neffati2019} \\
 & $1.8$, $1.92 \pm 0.05$ & \cite{Rieker2000} \\
Silica aerogels & $1.6-2.4$ & \cite{Woignier2020} \\
Agglomerates of carbon nanotubes & $2.6$ & \cite{Wang2015} \\
Ag nanowire arrays & $1.69$ & \cite{Xu2024} \\
\end{tabular}
\end{ruledtabular}
\end{table}

Percolation is the emergence of global connectivity in a system of locally connected objects. The emergence of a percolation cluster, which is an interconnected set of objects spanning the entire system, substantially changes the macroscopic properties, including transport properties. This phenomenon, i.e., the emergence of a percolation cluster, is referred to as the percolation transition and is a second-order phase transition. An example of such a phase transition is the sol-gel transition. One problem that remains poorly studied is the percolation of fractal aggregates. Despite its practical significance (for example, it can serve as a model of a composite based on a polymer matrix with embedded fractal carbon black aggregates~\cite{Zhang2024}), studying it involves considerable technical and analytical difficulties. Only a few studies have addressed the percolation of fractal aggregates.

In~\cite{Coupette2021}, network formation and percolation in carbon black systems were studied using Monte Carlo simulations and experimental methods. In the simulations, carbon black was represented as rigid aggregates consisting of impermeable spheres; such structures were generated using a diffusion-limited aggregation model. To determine the input parameters of the simulation, the authors experimentally characterized the microstructure and size distribution of carbon black aggregates. They simulated suspensions of these aggregates and determined the percolation threshold as a function of their size distribution. A quasi-universal relation was found between the percolation threshold and the weight-average radius of gyration of the aggregate ensemble. It was shown that higher-order moments of the size distribution do not affect the percolation threshold. In addition, the authors concluded that the concentration of large carbon black aggregates has a stronger effect on the percolation threshold than that of small aggregates.

In a series of works~\cite{Chatterjee2022,Chatterjee2023,Chatterjee2023a}, the connectivity percolation threshold ($\phi_c$) was studied for randomly placed, spherically symmetric fractal aggregates as a function of their fractal dimension $d_f$ in the range $1 \leqslant d_f \leqslant 3$, including the limiting cases of rigid rodlike particles ($d_f = 1$) and compact spheres ($d_f = 3$), as well as the corresponding critical volume fractions and connectivity radii. The study employed the mean-field approximation (MFA), estimates of the number of contacts between primary particles, and a mapping onto a model of fully penetrable spheres.

In particular, in~\cite{Chatterjee2022}, the case is analyzed in which two aggregates (each of radius $R$) are bonded if a pair of primary particles (each of diameter $\delta$)---one belonging to each aggregate---are separated by a specified distance. For sufficiently large aggregates, two regimes of the dependence of $\phi_c$ on $R/\delta$ were found: (i) for $d_f > 1.5$, contacts form near the contact point, and $\phi_c \approx (R/\delta)^{d_f - 3}$; (ii) for $d_f < 1.5$, deeper mutual interpenetration of the aggregates is required, and $\phi_c \approx (R/\delta)^{-d_f}$. For a fixed large value of $R/\delta$, the function $\phi_c(d_f)$ reaches a minimum at $d_f = 1.5$.

In~\cite{Chatterjee2023}, a model was developed that describes (i) the critical volume fraction at the percolation threshold ($\phi_c$) for a given connectivity radius and, equivalently, (ii) the critical connectivity radius ensuring percolation at a given volume fraction, for randomly distributed, spherically symmetric aggregates with mass fractal dimension $d_f$. The approach combines MFA estimates of the number of contacts between primary particles with a mapping onto an analogous model system of fully penetrable spheres. Results are presented for the critical volume fractions and connectivity radii for arbitrary values of the ratio of the connectivity radius to the aggregate radius $R$. As this ratio increases, a crossover occurs in the dependence of $\phi_c$ on $d_f$: for sufficiently small connectivity radii, $\phi_c$ as a function of $d_f$ has a minimum, while, for sufficiently large connectivity radii, the aggregates effectively behave as point objects and the dependence of $\phi_c$ on $d_f$ becomes monotonic. For aggregates made of electrically conducting primary particles, the conductivity $\sigma$ was estimated using the critical path approximation (CPA). The minimum of $\phi_c(d_f)$ at moderate connectivity radii manifests itself as a conductivity maximum when $\sigma$ is considered as a function of $d_f$ at a fixed volume fraction. The results suggest that, at a fixed volume fraction and aggregate radius, the conductivity of a nanocomposite is maximal for aggregates with an intermediate fractal dimension.

In~\cite{Chatterjee2023a}, the same connectivity percolation threshold model for spherically symmetric, randomly distributed fractal aggregates was generalized to the case of finite nonzero diameters of the hard cores of primary particles and of the connectivity shells. Two aggregates (each of radius $R$) are considered bonded if a pair of primary particles (each having hard-core diameter $\sigma$)---one belonging to each aggregate---have centers separated by a specified distance. Based on a mapping onto a model of penetrable spheres with finite nonzero hard-core diameters, effective apparent diameters were estimated for the impermeable cores and connectivity shells, allowing $\phi_c$ to be calculated. For sufficiently large aggregates, the same two regimes of the dependence of $\phi_c$ on $R/\sigma$ were confirmed: (i) for $d_f > 1.5$, contacts occur predominantly near the contact points, and $\phi_c \sim (R/\sigma)^{d_f-3}$; (ii) for $d_f < 1.5$, deeper mutual interpenetration is required, and $\phi_c \sim (R/\sigma)^{-d_f}$. For a fixed large value of $R/\sigma$, the dependence of $\phi_c$ on $d_f$ has a minimum near $d_f \approx 1.5$. Taken together, the obtained dependences consistently describe the behavior of the system over the entire specified range of $d_f$.

A significant problem in modeling percolation in an ensemble of fractal aggregates is that the ability of such aggregates to interpenetrate and form bonds depends not only on the fractal dimension but also on aggregate morphology and on the constituent primary particles. In computer simulations, different algorithms generate fractals with the same fractal dimension but different morphology, so that the simulation results depend on the aggregate generation algorithm. Table~\ref{tab:dfSimul} presents a summary of  typical fractal dimensions of 3D aggregates obtained via simulation.
\begin{table}
\caption{Typical fractal dimensions of 3D aggregates obtained via simulation\label{tab:dfSimul}}
\begin{ruledtabular}
\begin{tabular}{p{0.5\columnwidth} ll}
Simulation method & $d_f$ & Refs. \\
\colrule
Diffusion-limited cluster aggregation (DLCA)& $1.85\pm0.05$ & \cite{Wu2019} \\
DLCA, consolidated range & $1.75-1.85$ & \cite{Wu2013,Jungblut2019,Tang2000} \\
Reaction-Limited Cluster Aggregation (RLCA) & $2.1\pm0.05$ & \cite{Wu2019} \\
RLCA, consolidated range & $1.9-2.1$ & \cite{Jungblut2019,Tang2000} \\
diffusion-limited aggregation (DLA)& $\approx 2.50$ & \cite{Xia2022,NicolasCarlock2019} \\
Cluster--cluster aggregation (CCA) & $1.63-1.72$ & \cite{Cerbelaud2014} \\
3D branched aggregates & $1.7118-2.2115$ & \cite{Karaseva2026} \\
3D spherical aggregates & $2.2115-2.99$ & \cite{Karaseva2026} \\
\end{tabular}
\end{ruledtabular}
\end{table}

The criterion for bond formation and the adopted mechanism of electrical conductivity are also matters of convention. In~\cite{Chatterjee2022,Chatterjee2023,Chatterjee2023a}, constructing the models required parameters such as the aggregate radius, primary particle radius, hard-core radius, and soft-shell thickness, together with assumptions about the equivalence and spherical symmetry of all aggregates, the impermeability of primary particles, and the nature of electrical conductivity. Modeling and simulation of  geometrical structure, aggregation, and conductivity for carbon black nanocomposites was performed in several works\cite{Cerbelaud2014,Mazaheri2021,Ji2021,Payandehpeyman2023,Boomhendi2026,Karaseva2026}.

The aim of the present study is to develop a minimal model of percolation of fractal aggregates containing as few parameters as possible and to study this model both through direct computer simulation and within the mean-field approximation (MFA). Such a model makes it possible to examine the fundamental properties of percolation in these systems and is intended to serve as a basis for its subsequent refinement and for the construction of more realistic models.

\section{Methods}\label{sec:methods}
\subsection{Basic assumptions}

Consider a system of fractal aggregates and assume that
\begin{enumerate}
\item all aggregates are identical;
\item each aggregate is spherically symmetric;
\item the internal morphology of an aggregate is not explicitly modeled;
\item each aggregate is characterized by the fractal dimension $d_f$ ($1 \leqslant d_f < 3$);
\item the system is defined on a three-dimensional torus $T^3=[0,L)^3$.
\end{enumerate}
Thus, a fractal aggregate is replaced by an effective spherically symmetric object with a specified density profile.

Let the mass of an aggregate contained in a sphere of radius $r$ concentric with the aggregate satisfy
\begin{equation}
M(r) = m_0\frac{4\pi}{d_f}\left(\frac{r}{a}\right)^{d_f},
\end{equation}
where $m_0$ is a characteristic mass and $a$ is a characteristic length. The corresponding radial density profile is
\begin{equation}\label{eq:rho-vs-r}
\rho(r)=\frac{1}{4\pi r^2}\frac{\mathrm{d}M}{\mathrm{d}r}
= \frac{m_0}{a^3}\left(\frac{r}{a}\right)^{d_f-3}.
\end{equation}
In what follows, for brevity, the density is measured in units of $\rho_0=m_0 a^{-3}$; that is, $\rho$ is replaced  by $\rho/\rho_0$, while the same notation $\rho$ for the dimensionless density is  retained.

Note that, for the adopted density profile~\eqref{eq:rho-vs-r}, each aggregate formally has infinite extent and infinite mass:
\[
M(r)\propto r^{d_f}\to\infty \quad (r\to\infty,\ d_f>0).
\]
One could introduce an aggregate radius $R_a$ by truncating the profile at $r=R_a$, but this would introduce an additional parameter and length scale and would require an independent method for determining $R_a$. We do not introduce such a cutoff in the present work. In the pair formulation of the model (Section~\ref{sec:model-II-pair}), only pair quantities, rather than the total density, are used, so the infinite mass of an individual aggregate does not enter the definitions; moreover, the pair interaction potential is integrable over $\mathbb R^3$, so that the thermodynamic limit is well-defined without truncation.

The distance on the torus is defined as
\begin{equation}
d_{ij} = \left[ \sum_{\alpha=1}^{3} \min \left( \left|r_i^{(\alpha)}-r_j^{(\alpha)}\right|,
L-\left|r_i^{(\alpha)}-r_j^{(\alpha)}\right| \right)^2 \right]^{1/2}.
\end{equation}
Consider two aggregates whose centers are separated by the torus distance $d_{ij}$. Along the shortest geodesic connecting them, the combined pair density is
\begin{equation}
\rho_{\mathrm{pair}}(x) = \frac{x^{d_f-3} + (d_{ij}-x)^{d_f-3}}{a^{d_f-3}}.
\end{equation}
The minimum of $\rho_{\mathrm{pair}}(x)$ is attained at $x=d_{ij}/2$. Accordingly, the minimum value of the pair density between these aggregates is
\begin{equation}\label{eq:eta}
\eta_{ij} = \min_x \rho_{\mathrm{pair}}(x)
= 2 \left( \frac{d_{ij}}{2a} \right)^{d_f-3}.
\end{equation}
In our minimal model, $\eta_{ij}$ is the basic characteristic of the pair interaction. It satisfies
\begin{equation}
\eta_{ij}\to \infty \qquad \text{as } d_{ij}\to 0,
\end{equation}
and
\begin{equation}
\eta_{ij}\to 0 \qquad \text{as } d_{ij}\to \infty.
\end{equation}
In what follows, $\eta_{ij}$~\eqref{eq:eta} is used  when referring to the minimum density between the $i$-th and $j$-th aggregates, and
\begin{equation}\label{eq:etad}
\eta(d) = 2 \left( \frac{d}{2a} \right)^{d_f-3},
\end{equation}
when referring to aggregates separated by distance $d$. Thus, the notation is chosen according to whether aggregate indices or the interaggregate distance is more convenient in a given context.

Since $d_f<3$,
\begin{equation}
\rho(r)\to \infty \qquad \text{as } r\to 0.
\end{equation}
This property ensures automatic suppression of strong overlap of aggregates.

\subsection{Connectivity criteria}
We defer consideration of the rule for placing aggregates in space and begin with the rule for establishing connectivity between aggregates.

\subsubsection{Probabilistic connectivity criterion}
We assume that bond formation between aggregates is random. After the aggregates have been placed, bonds between them are created independently with probabilities $p_{ij}$ defined as
\begin{equation}\label{eq:pij}
p_{ij} = \Pr(A_{ij}=1) = \exp \left( - \frac{\rho_c}{\eta_{ij}} \right),
\end{equation}
where $A$ is the adjacency matrix of the graph and $\rho_c>0$ is a characteristic density.
It is convenient to introduce a characteristic distance $R_\text{ss}>0$ such that $\rho_c = \eta(R_\text{ss})$. The characteristic density $\rho_c$ and the characteristic distance $R_\text{ss}$ are related by
\begin{equation}\label{eq:rhoc}
\rho_c = 2\left(\frac{R_\text{ss}}{2a}\right)^{d_f-3}.
\end{equation}
In the present problem, $R_\text{ss}$ is the natural length scale, so we set $a=R_\text{ss}$. In what follows, all distances are measured in units of $R_\text{ss}$. In these units, $\rho_c = 2^{4-d_f}$.
Accordingly, the bond probability is
\begin{equation}\label{eq:pijdl}
p_{ij} = \exp \left( -d_{ij}^{3-d_f} \right).
\end{equation}
As for the minimum density, both notations $p_{ij}$ and $p(d)$ are use depending on the context. Using~\eqref{eq:eta}, the probability of bond formation between aggregates separated by distance $d$ is
\begin{equation}\label{eq:p-vs-d}
 p(d) = \exp \left( - d^{3-d_f} \right).
\end{equation}
The limiting cases are
\begin{align}
d&\to 0, && p(d)\to 1,\\
d&=1, && p(d)=e^{-1},\\
d&\to\infty, && p(d)\to 0.
\end{align}
Since $d_f<3$, the connectivity probability is a decreasing function of $d$ (although it decreases very slowly as $d_f \to 3$), and no cutoff radius is required.

When modeling on a torus $T^3$, distances are bounded above, so $\eta_{ij}$ has a positive lower bound and $p_{ij}$ has a positive lower bound $p_{\min}>0$. This should be taken into account when interpreting finite-size results: the torus should not be regarded as a physical regularization of the infinite-mass profile; it is merely a finite-size formulation.

Consider now the limiting cases.
For $d_f=1$, Eq.~\eqref{eq:p-vs-d} yields a Gaussian-like kernel
\begin{equation}\label{eq:Gauss-kernel}
p(d) = \exp \left( -d^2 \right).
\end{equation}
For $d_f=2$, Eq.~\eqref{eq:p-vs-d} yields an exponential kernel
\begin{equation}\label{eq:exp-kernel}
p(d) = \exp \left( -d \right).
\end{equation}
As $d_f \to 3$, Eq.~\eqref{eq:p-vs-d} implies that the bond probability becomes independent of distance:
\begin{equation}\label{eq:dindep}
p(d) \to e^{-1}.
\end{equation}

\begin{figure}[!htb]
  \centering
  \includegraphics[width=\columnwidth]{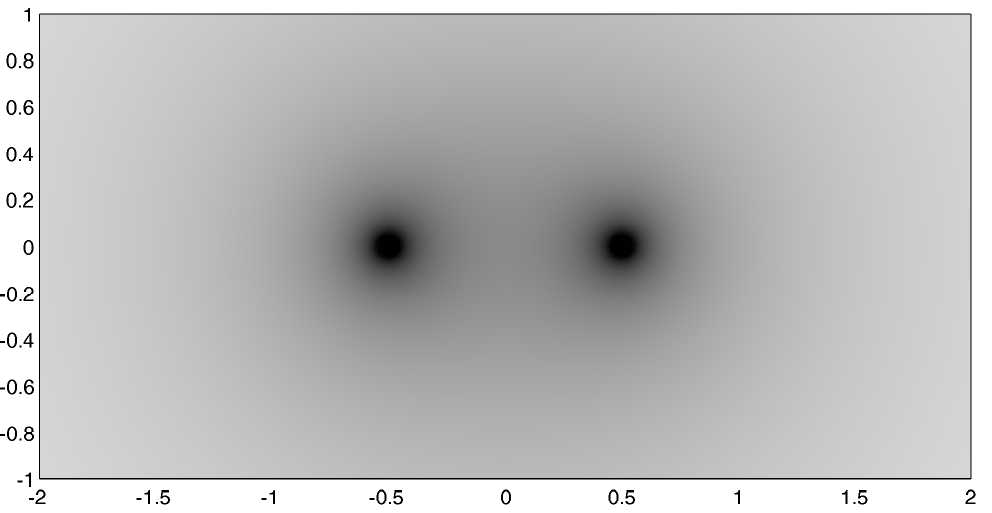}
  \caption{Density distribution around two fractal aggregates with $d_f=2.5$}\label{fig:fractalaggregates2}
\end{figure}

Figure~\ref{fig:fractalaggregates2} shows the combined density distribution around two aggregates with fractal dimension $d_f=2.5$. A planar cross-section passing through both aggregate centers is shown.

\subsubsection{Deterministic connectivity criterion}

If the probabilistic rule~\eqref{eq:p-vs-d} is replaced by
\begin{equation}\label{eq:soft-shell}
A_{ij} = \Theta(1-d_{ij}),
\end{equation}
where $\Theta$ is the Heaviside function, it follows that aggregates are bonded if $d_{ij}<1$. Consequently, the model reduces to the classical continuum percolation problem for penetrable spheres of diameter 1. Classical continuum percolation models include fully penetrable spheres and penetrable concentric shells~\cite{Torquato1983,Sevick1988}.

\subsection{Placement of aggregates}
\label{sec:placement}

\subsubsection{Model I: independent placement}

In the simplest version of the model, spatial correlations in the arrangement of aggregates are absent; that is, the aggregate centers form a Poisson point process on $T^3$ with intensity $\lambda$. Equivalently, the number of aggregates is Poisson-distributed, $N\sim\mathrm{Poisson}(\lambda |T^3|)$, and, conditioned on $N$, the centers are independently and uniformly distributed:
\begin{equation}
\mathbf r_i \sim U(T^3).
\end{equation}
Here $U(T^3)$ denotes the uniform distribution on $T^3$. The proposed model is highly idealized, since in real systems strong overlap of fractal aggregates is unlikely. Model I is intended primarily to estimate the effect of the placement rule on the percolation threshold and to compute the percolation threshold within the MFA, which is straightforward for this model.

\subsubsection{Model II: pair soft repulsion\label{sec:model-II-pair}}

\paragraph{Pair compatibility probability.}
Suppose that $k-1$ aggregates have already been placed in $T^3$. Let the trial aggregate, i.e., the $k$-th aggregate, be placed at a point $\mathbf{r}_{k}\in T^3$.
For each previously placed aggregate $i$, define the probability that a bond between the trial aggregate and the $i$-th aggregate would form:
\begin{equation}
p_{i,k} = \Pr(A_{i,k}=1) = \exp\left(-d_{i,k}^{3-d_f}\right).
\end{equation}
The pair compatibility probability is defined as the complement of the bond probability:
\begin{equation}\label{eq:q-pair}
q_{i,k} = 1-p_{i,k} = 1-\exp\left(-d_{i,k}^{3-d_f}\right).
\end{equation}

\paragraph{Placement distribution.}
Given a fixed configuration $\{\mathbf r_i\}$ of already placed aggregates, the conditional probability density for placing a new aggregate at $\mathbf r\in T^3$ is defined as
\begin{multline}\label{eq:placement-pair}
P_{\mathrm{place}}(\mathbf r\mid\{\mathbf r_i\})
=
\frac{1}{Z(\{\mathbf r_i\})} \prod_i q_i(\mathbf r)\\
=
\frac{1}{Z(\{\mathbf r_i\})} \exp\left[-U(\mathbf r)\right],
\end{multline}
where $q_i(\mathbf r)=q\bigl(d(\mathbf r,\mathbf r_i)\bigr)$ and the effective pair potential is
\begin{multline}\label{eq:U-pair}
U(\mathbf r) = -\sum_i \ln q_i(\mathbf r) \\=
-\sum_i
\ln \left(
1-\exp\left(-d(\mathbf r,\mathbf r_i)^{3-d_f}\right)
\right),
\end{multline}
and the normalization is
\begin{equation}
Z(\{\mathbf r_i\}) = \int_{T^3} \exp\left(-U(\mathbf r')\right)\, \mathrm{d}^3 r'.
\end{equation}
In the equilibrium formulation, the joint distribution of $N$ aggregates (vertices of the graph) is assumed to have the Gibbs form with pair potential
\begin{equation}\label{eq:v-pair}
v(d) = -\ln q(d) = -\ln \left(1-\exp\left(-d^{3-d_f}\right)\right).
\end{equation}

\paragraph{Properties of the pair potential.}
As $d \to 0$,
\begin{equation}
q(d)  \approx  d^{3-d_f},
\end{equation}
and
\begin{equation}
v(d) \approx (d_f - 3)\ln d + O(1) \to +\infty.
\end{equation}
Thus, as $d \to 0$, the potential diverges logarithmically, which suppresses strong overlap of aggregates.
For large distances,
\begin{equation}
v(d) \simeq p(d)= \exp\left(-d^{3-d_f}\right).
\end{equation}
The potential decays as $\exp\left(-d^{3-d_f}\right)$, and
\begin{equation}
\int_{T^3} v \left(d(\mathbf 0,\mathbf r)\right)\,\mathrm{d}^3 r < \infty.
\label{eq:integrable}
\end{equation}
Consequently, the pair potential~\eqref{eq:v-pair} is integrable in three-dimensional space, and the corresponding Gibbs process has a well-defined thermodynamic limit without introducing a cutoff radius.

Probabilistic connectivity is not a new concept for systems in which electrical contact goes beyond hard geometric contact: in composites, geometric and electrical percolation differ because of tunneling and finite contact conductance~\cite{Balberg2004}. The distinctive feature of the present model is that the same function $p(d)$ determines both the edge probability and, through $q=1-p$, the compatibility probability for aggregate placement.
\paragraph{Consistency with connectivity.}
Equations~\eqref{eq:q-pair} and~\eqref{eq:placement-pair} are based on the same bond probability $p(d)$ as the connectivity probability~\eqref{eq:pij}; the placement factor is $q(d)=1-p(d)$. Thus, placement is suppressed precisely for those pairs of aggregates that would most likely be bonded. This behavior appears physically justified: if the distance between the newly placed aggregate and the nearest previously placed aggregate is large, the latter has little effect on placement and is unlikely to form a bond with the new aggregate; conversely, at small distances, placement in the neighborhood is strongly suppressed, but if placement occurs, the bond probability is close to unity. The model contains no parameters other than $d_f$.

\subsubsection{Description of the model in graph-theoretic language}
Thus, a set of identical, spherically symmetric fractal aggregates with fractal dimension $d_f$ is represented as a random geometric graph with a prescribed bond-probability function.

Let the vertex set be $V=\{\mathbf r_1,\ldots,\mathbf r_N\}$, where $\mathbf r_i$ are the position vectors of the aggregates. The random graph then has the form
\begin{equation}
G=(V,E),
\end{equation}
where $A=(A_{ij})$ is the adjacency matrix and
\begin{equation}
A_{ij}
\sim
\mathrm{Bernoulli}(p_{ij}).
\end{equation}
In particular,
\begin{equation}
\Pr(A_{ij}=1)=p_{ij}.
\end{equation}
Under independent placement of aggregates (Model I), this yields a random connection model on Poisson points. Under placement with effective repulsion (Model II), it yields a generalization of a random geometric graph with soft repulsion. In both cases, the bond probability between vertices $i$ and $j$ is given by~\eqref{eq:pij}.

\subsubsection{Relation to known models}
One can forbid close placement of aggregates altogether. Introduce a hard-core distance $R_\text{hc}<1$: aggregates cannot be closer than $R_\text{hc}$. Formally, it is convenient to express this condition through the maximum admissible density at the midpoint between aggregates. Let $\rho_{\max}=\eta(R_\text{hc})$, with $\rho_{\max}>\rho_c$. Then
\begin{equation}
R_\text{hc} = 2\left(\frac{2}{\rho_{\max}}\right)^{1/(3-d_f)}.
\end{equation}
The condition $R_\text{hc}<1$ is equivalent to $\rho_{\max}>\rho_c$.

Placement becomes deterministic:
\begin{equation}
q(d)=\Theta(d-R_\text{hc})
=
\begin{cases}
0, & d < R_\text{hc},\\
1, & d \geqslant R_\text{hc}.
\end{cases}
\end{equation}
That is, placement is forbidden for $d<R_\text{hc}$, while for $d \geqslant R_\text{hc}$ there are no restrictions on placement. Connectivity remains probabilistic and is given by~\eqref{eq:p-vs-d}. We refer to this as Model IIIa.

If connectivity is also deterministic, then
\begin{equation}
A_{ij} = \Theta(1-d_{ij})\Theta(d_{ij}-R_\text{hc}),
\end{equation}
i.e., edges exist only in the shell
\[
R_\text{hc} \leqslant d_{ij} < 1.
\]
The boundary values at $d_{ij}=R_\text{hc}$ and $d_{ij}=1$ are immaterial in the continuum formulation. The condition $R_\text{hc}<1$ is necessary and sufficient for this shell to be nonempty. Unlike Model II, where the placement kernel $q(d)=1-p(d)$ is continuous (and smooth for $d>0$), here the placement kernel is stepwise. This model, which corresponds to the classical hard-core--soft-shell model, is referred to as Model IIIb.

\subsubsection{Placement protocol: RSA and equilibrium measure}\label{sec:protocol}

Formula~\eqref{eq:placement-pair} defines the conditional placement probability for a fixed configuration of already placed aggregates. To define the joint distribution of $N$ vertices, one must specify the placement protocol.

\paragraph{Sequential insertion (RSA).}
If vertices are added sequentially and the positions of previously inserted vertices remain fixed, the resulting distribution is a random sequential adsorption (RSA) distribution. Specifically, the joint probability density of $N$ vertices (with respect to $\prod_i \mathrm{d}^3 r_i$) has the form
\begin{multline}\label{eq:rsa-joint}
P_{\mathrm{RSA}}(\mathbf r_1,\ldots,\mathbf r_N)\\
=
\prod_{k=1}^{N}
Z_k^{-1}\left(\{\mathbf r_1,\ldots,\mathbf r_{k-1}\}\right)
\prod_{1\leqslant i<k\leqslant N}
q_{ik},
\end{multline}
where
\begin{multline}\label{eq:rsa-Zk}
Z_k\left(\{\mathbf r_1,\ldots,\mathbf r_{k-1}\}\right)
=
\int_{T^3}
\exp\left(-\sum_{i=1}^{k-1}v_i(\mathbf r')\right)\, \mathrm{d}^3r',
\\
v_i(\mathbf r')=-\ln q\left(d(\mathbf r',\mathbf r_i)\right),
\end{multline}
with $Z_1=L^3$. Unlike the equilibrium measure
\begin{multline}\label{eq:gibbs}
P_{\mathrm{eq}}(\mathbf r_1,\ldots,\mathbf r_N)
= \mathcal Z_N^{-1} \prod_{1\leqslant i < k\leqslant N} q_{ik},
\\
\mathcal Z_N = \int_{(T^3)^N}\prod_{i<k} q_{ik} \prod_i \mathrm{d}^3r_i,
\end{multline}
the normalizations $Z_k$ in~\eqref{eq:rsa-joint} depend on the configuration $\{\mathbf r_1,\ldots,\mathbf r_{k-1}\}$, so $P_{\mathrm{RSA}}$ does not coincide with the Gibbs measure~\eqref{eq:gibbs} with pair potential $v(d)=-\ln q(d)$. In particular, the percolation threshold in the RSA protocol may differ from the equilibrium threshold and, if the process starts from a nonempty configuration, may depend on that initial configuration.

\paragraph{Equilibrium measure.}
To sample the equilibrium distribution, one can use a Markov chain Monte Carlo algorithm with single-vertex moves. For a symmetric proposal distribution, a move of vertex $i$ is accepted with probability
$\min\left\{1, \exp\left[-\Delta U\right] \right\}$, where
\begin{equation}
\Delta U
=
\sum_{j\ne i}
\left[
v \left(d_{ij}^{\mathrm{new}}\right)
-
v \left(d_{ij}^{\mathrm{old}}\right)
\right],
\end{equation}
where $v$ is defined by Eq.~\eqref{eq:v-pair} and $\Delta U=U_{\mathrm{new}}-U_{\mathrm{old}}$ is the corresponding change in the potential energy.

\subsection{Percolation}
\subsubsection{Estimation of the percolation threshold within the mean-field approximation}
In a series of works~\cite{Chatterjee2022,Chatterjee2023,Chatterjee2023a}, a method for estimating the percolation threshold within the MFA using the connectivity matrix was employed. In this approach, the critical concentration is determined by the condition
\begin{equation}\label{eq:nc-vs-lambda}
\lambda_{\max}(\langle M\rangle)=1,
\end{equation}
where $\langle M\rangle$ is the averaged connectivity matrix. In our case, the entries of the connectivity matrix are
\begin{equation}\label{eq:Mij}
M_{ij} = \langle A_{ij}\rangle = p(d_{ij}),\qquad M_{ii}=0.
\end{equation}
In~\cite{Chatterjee2022,Chatterjee2023,Chatterjee2023a}, preliminary averaging is employed, i.e., an approximation in which fluctuations in the number of contacts between particles are ignored and the connectivity matrix is replaced by its average over orientations (or realizations). In the present problem, this approximation is implemented as follows. We consider $N$ vertices on $T^3=[0,L)^3$ with periodic boundary conditions. Instead of the random matrix with entries~\eqref{eq:Mij}, the averaged matrix $\langle M\rangle$ is used, whose off-diagonal entries are all equal to the pair average of $p(d)$. For a Poisson process and a function $p$ depending only on distance, this pair average is
\begin{equation}\label{eq:mean-p}
\langle p \rangle = \frac{1}{L^3}\int_{T^3} p(\mathbf{r})\,\mathrm{d}^3 r.
\end{equation}
Here $p(\mathbf{r}) = p(|\mathbf{r}|) = \exp(-|\mathbf{r}|^{3-d_f})$ is the probability that two vertices whose centers are separated by the displacement $\mathbf{r}$ are bonded, and $|\mathbf{r}|$ denotes the torus distance. Since the diagonal of $\langle M\rangle$ is zero, its largest eigenvalue is $(N-1)\langle p\rangle$, so condition~\eqref{eq:nc-vs-lambda} becomes $(N-1)\langle p\rangle=1$ for fixed $N$; in the Poisson case, $N$ is replaced by its mean $\lambda L^3$.

If $L$ is much larger than the characteristic interaction range of $p$ (this approximation fails as $d_f \to 3$, where the interaction range diverges), then
$$
\langle p \rangle \approx \frac{V_{\text{eff}}}{L^3},
$$
where $V_{\text{eff}}$ is the effective interaction volume, i.e., the integral of the bond probability over the accessible space; in the infinite-space limit it is defined by the integral over $\mathbb{R}^3$. For a Poisson point process with density $n$, the mean degree (the mean number of bonds per vertex) is
\[
\langle k \rangle = n \int_{T^3} p(\mathbf{r}) \, \mathrm{d}^3r = n V_{\text{eff}},
\]
so $V_{\text{eff}}$ can be interpreted as the effective volume per vertex for bond formation.
If the torus is sufficiently large for finite-size (wrapping) effects to be negligible, the integral over the torus can be approximated by the integral over all of $\mathbb{R}^3$:
\begin{equation}\label{eq:approxVeff}
V_{\text{eff}} \approx 4\pi \int_0^\infty r^2 \exp(-r^{3-d_f}) \, \mathrm{d}r = \frac{4\pi}{3-d_f} \Gamma\left( \frac{3}{3-d_f} \right),
\end{equation}
when $d_f<3$.

The averaged connectivity matrix has the form
\[
\langle M \rangle = \langle p \rangle (\mathbf{1}\mathbf{1}^T - I),
\]
where $\mathbf{1}$ is the column vector of ones and $\mathbf{1}\mathbf{1}^T$ is the all-ones matrix. The matrix $\mathbf{1}\mathbf{1}^T$ has exactly one nonzero eigenvalue, equal to $N$ (since its trace is $N$ and its rank is $1$). Consequently,
\[
\lambda_{\max}(\langle M \rangle) = (N-1)\langle p \rangle.
\]
For $N \gg 1$,
\[
\lambda_{\max}(\langle M \rangle) \approx N \frac{V_{\text{eff}}}{L^3} = n V_{\text{eff}}.
\]
Thus, after preliminary averaging, the largest eigenvalue of the connectivity matrix is approximately $n V_{\text{eff}}$ (and, for $N\ge2$, this is also its spectral radius). Within this approximation, condition~\eqref{eq:nc-vs-lambda} yields $n_c \simeq V_{\text{eff}}^{-1}$. Using~\eqref{eq:approxVeff},
\begin{equation}\label{eq:nc-vs-df}
n_c \simeq \left(\frac{4\pi}{3-d_f} \Gamma\left( \frac{3}{3-d_f} \right)\right)^{-1}.
\end{equation}
We emphasize that the resulting formula is valid only when finite-size effects can be neglected ($V_\text{eff} \ll L^3$), which, as noted above, fails as $d_f \to 3$. For a Poisson process, $N\gg1$ should be understood as $nL^3\gg1$.

\subsubsection{Computer simulation}
Percolation analysis is performed using the wrapping probability, i.e., the probability that a cluster wrapping around the torus exists:
\begin{equation}
P_{\mathrm{wrap}}(n,d_f,L)
=
\Pr\{\text{a wrapping cluster exists}\},
\end{equation}
where the aggregate number density is
\begin{equation}
n=\frac{N}{L^3}.
\end{equation}
The finite-size critical concentration $n_c(L)$ is determined by the condition
\begin{equation}
P_{\mathrm{wrap}}\bigl(n_c(L),d_f,L\bigr)=\frac{1}{2},
\end{equation}
with a fixed definition of the wrapping event and a fixed torus aspect ratio. The thermodynamic percolation threshold is then obtained by extrapolating $n_c(L)$ as $L\to\infty$.

\subsection{Electrical conductivity of the network}

Each pair of vertices is characterized by two quantities:
\begin{enumerate}
\item the bond probability $p_{ij}$;
\item the bond strength $\eta_{ij}$.
\end{enumerate}
After the random graph is generated, the adjacency matrix has the form
\begin{equation}
A_{ij}
=
\begin{cases}
1,&\text{the edge exists},\\
0,&\text{the edge does not exist}.
\end{cases}
\end{equation}
The conductance of a realized edge is defined as
\begin{equation}
g_{ij} = g_0 A_{ij}d_{ij}^{d_f-3},
\label{conductance}
\end{equation}
where $g_0$ is the edge conductance at $d_{ij}=1$ (in units of $R_\text{ss}$). Since $d_f<3$, the conductance of a realized bond is proportional to the bond strength $\eta_{ij}$ up to a constant factor. Thus, in the absence of an edge, the conductance is automatically zero.

For a given realization of the graph, the vertex potentials satisfy the Kirchhoff equations
\begin{equation}
\sum_j g_{ij} (V_i-V_j) = 0
\end{equation}
at all internal vertices, supplemented by the chosen boundary conditions. To calculate the effective conductivity, the torus is cut along one direction, while periodic boundary conditions are retained in the transverse directions, and a potential difference is applied between the opposite boundaries. The effective conductivity is then determined from the total current $I$ and the applied voltage $\Delta V$ as
\begin{equation}
\sigma_{\mathrm{eff}}=\frac{I L}{A\,\Delta V},
\end{equation}
where $A$ is the cross-sectional area in the transverse directions. If no wrapping cluster exists, the effective conductivity between the boundaries is zero; otherwise, the calculation is performed on the wrapping cluster.

\subsection{Final formulation of the minimal model}\label{sec:final-model}
The minimal model is defined by the following relations. All lengths are measured in units of $R_\text{ss}$, so that $a=R_\text{ss}$ and all distances below are dimensionless; $d(\cdot,\cdot)$ denotes the torus distance used in $d_{ij}$.
\begin{equation}
\label{eq:final-model}
\begin{aligned}
& 1\leqslant d_f<3, \quad T^3=[0,L)^3,\\[1mm]
& d_{ij} = \left[ \sum_{\alpha=1}^{3} \min \left( \left|r_i^{(\alpha)}-r_j^{(\alpha)}\right|,
L-\left|r_i^{(\alpha)}-r_j^{(\alpha)}\right| \right)^2 \right]^{1/2},
\\[1mm]
& p_{ij} = \Pr(A_{ij}=1)= \exp \left( -d_{ij}^{3-d_f} \right),\\[1mm]
& A_{ij}\sim\operatorname{Bernoulli}(p_{ij})\quad(i<j),\quad
A_{ji}=A_{ij},\quad A_{ii}=0,\\[1mm]
& g_{ij} = g_0 A_{ij}d_{ij}^{d_f-3},\\[1mm]
& v_i(\mathbf r) = -\ln \left( 1-\exp \left( -d(\mathbf r,\mathbf r_i)^{3-d_f} \right) \right),\\[1mm]
& P_{\mathrm{place}}(\mathbf r\mid\{\mathbf r_i\}) =
\begin{cases}
L^{-3}, & \text{Model I},\\[1mm]
Z^{-1}\exp\left[-\displaystyle\sum_i v_i(\mathbf r)\right],
& \text{Model II},
\end{cases}\\[1mm]
& Z(\{\mathbf r_i\}) = \int_{T^3} \exp \left[ -\sum_i v_i(\mathbf r') \right]\, \mathrm{d}^3r',
\end{aligned}
\end{equation}
where $g_0$ is a constant conductance scale.

\subsection{Simulation details}

The simulation box was $T^3=[0,L)^3$ with $L=15$ (in units of $R_\text{ss}$). To assess finite-size effects, a smaller box with $L=10$ was also used. Aggregate centers (vertices) were added sequentially, and the existence of a wrapping (percolating) cluster was detected using the method of~\cite{Mertens2012}. A total of 500 independent trials were performed, and the dependence of the wrapping probability on the aggregate number density was obtained. The finite-size threshold $n_c(L)$ was estimated as the concentration at which the wrapping probability equals $1/2$. Since the aim was to identify the main trends rather than to obtain a precise value of the percolation threshold, no scaling analysis was performed. When calculating electrical conductivity, the results were averaged over 100 independent runs for Model I and over 30 runs for Model II.
The error bars in the figures correspond to the standard error of the mean.
To compare the two placement rules, the radial distribution function was computed.

\section{Results\label{sec:results}}
\begin{figure}[!htbp]
  \centering
  \includegraphics[width=\columnwidth]{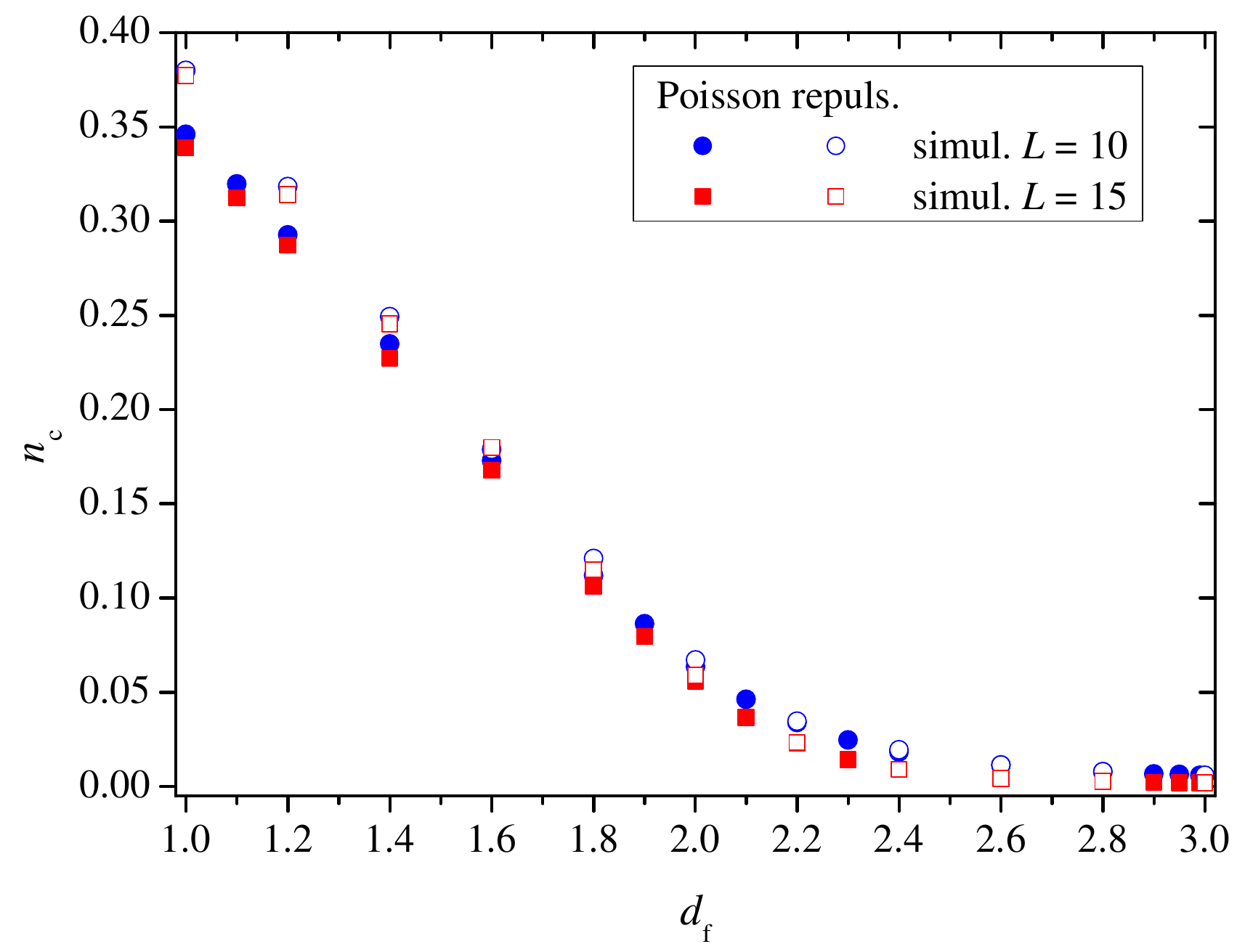}
  \caption{Dependence of the percolation threshold $n_c$ on the fractal dimension $d_f$ for two system sizes ($L=10,15$) and two aggregate placement rules}\label{fig:percolation}
\end{figure}

Figure~\ref{fig:percolation} shows the dependence of the finite-size percolation threshold on the fractal dimension for two system sizes and two aggregate placement rules. The finite-size effect is insignificant: an increase in system size leads to a slight decrease in the threshold. The presence of effective repulsion between aggregates also leads to a slight decrease in the threshold.

\begin{figure}[!htbp]
  \centering
  \includegraphics[width=\columnwidth]{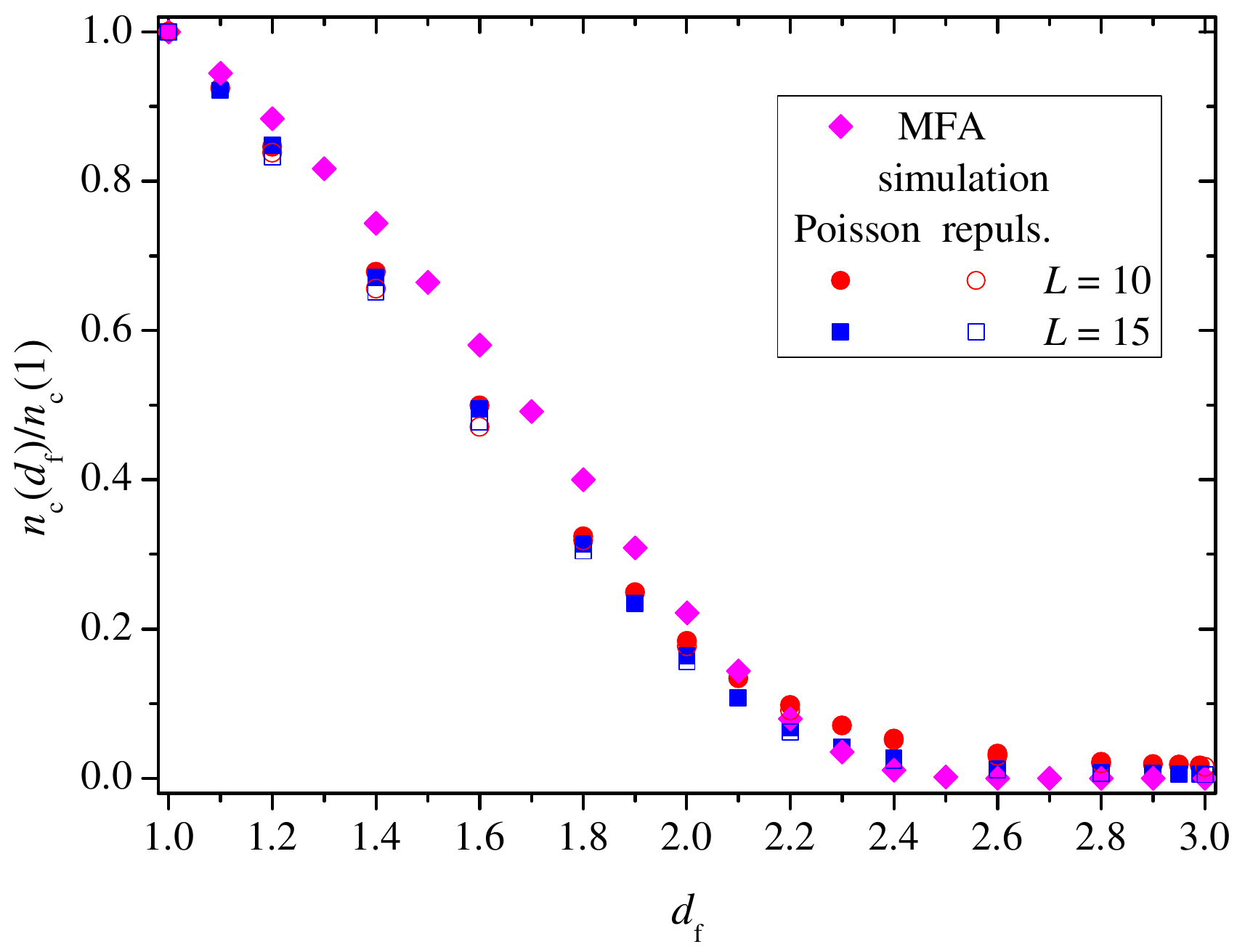}
  \caption{Normalized percolation threshold $n_c$ as a function of the fractal dimension $d_f$ for two system sizes ($L=10,15$) and two aggregate placement rules; for comparison, the MFA estimate~\eqref{eq:nc-vs-df} is shown}\label{fig:norm-percolation}
\end{figure}

For comparison with MFA estimates, it is convenient to use the normalized threshold $n_c(d_f)/n_c(1)$. Figure~\ref{fig:norm-percolation} shows the normalized percolation threshold as a function of the fractal dimension for two system sizes and two aggregate placement rules. For comparison, the MFA estimate~\eqref{eq:nc-vs-df} is also shown. Since, as $d_f \to 3$, the bond probability depends increasingly weakly on distance, the deviation of the simulation results from the MFA predictions becomes more pronounced for the smaller system at $d_f \gtrapprox 2.2$.

\begin{figure}[!htbp]
  \centering
  \includegraphics[width=\columnwidth]{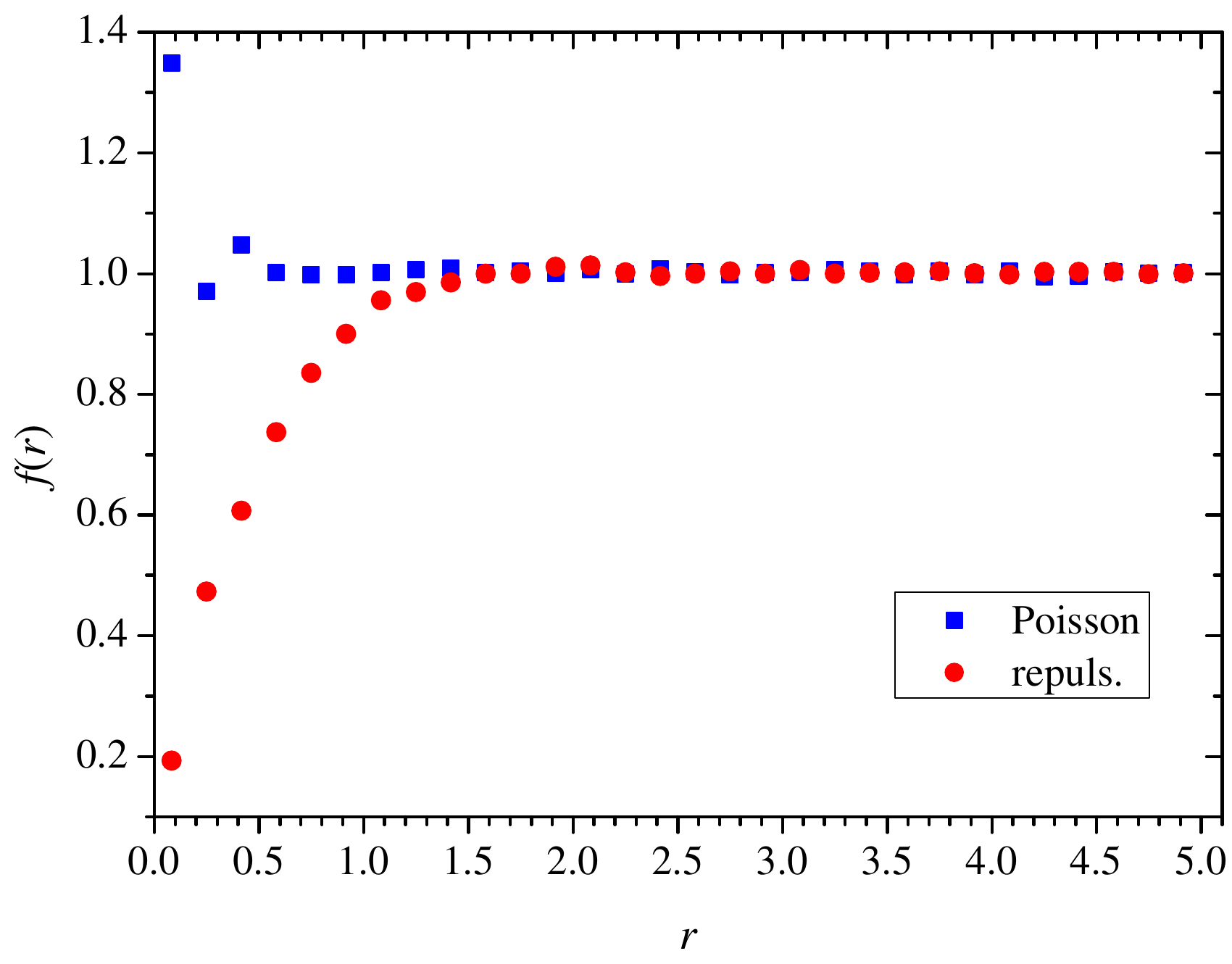}
  \caption{Example of the radial distribution function for $L=10$ and $d_f=2$; the curve was obtained from 1000 trials, and the bin width was 0.5.}\label{fig:fr}
\end{figure}

Figure~\ref{fig:fr} shows an example of the radial distribution function for $L=10$ and $d_f=2$; the curve was obtained from 1000 trials, and the bin width was 0.5. At large distances, $d \gtrapprox 2$, correlations vanish in both models. In the presence of effective repulsion between aggregates, close placement is suppressed. For independent placement of aggregates, correlations are absent at all distances.

\begin{figure}[!htbp]
  \centering
  \includegraphics[width=\columnwidth]{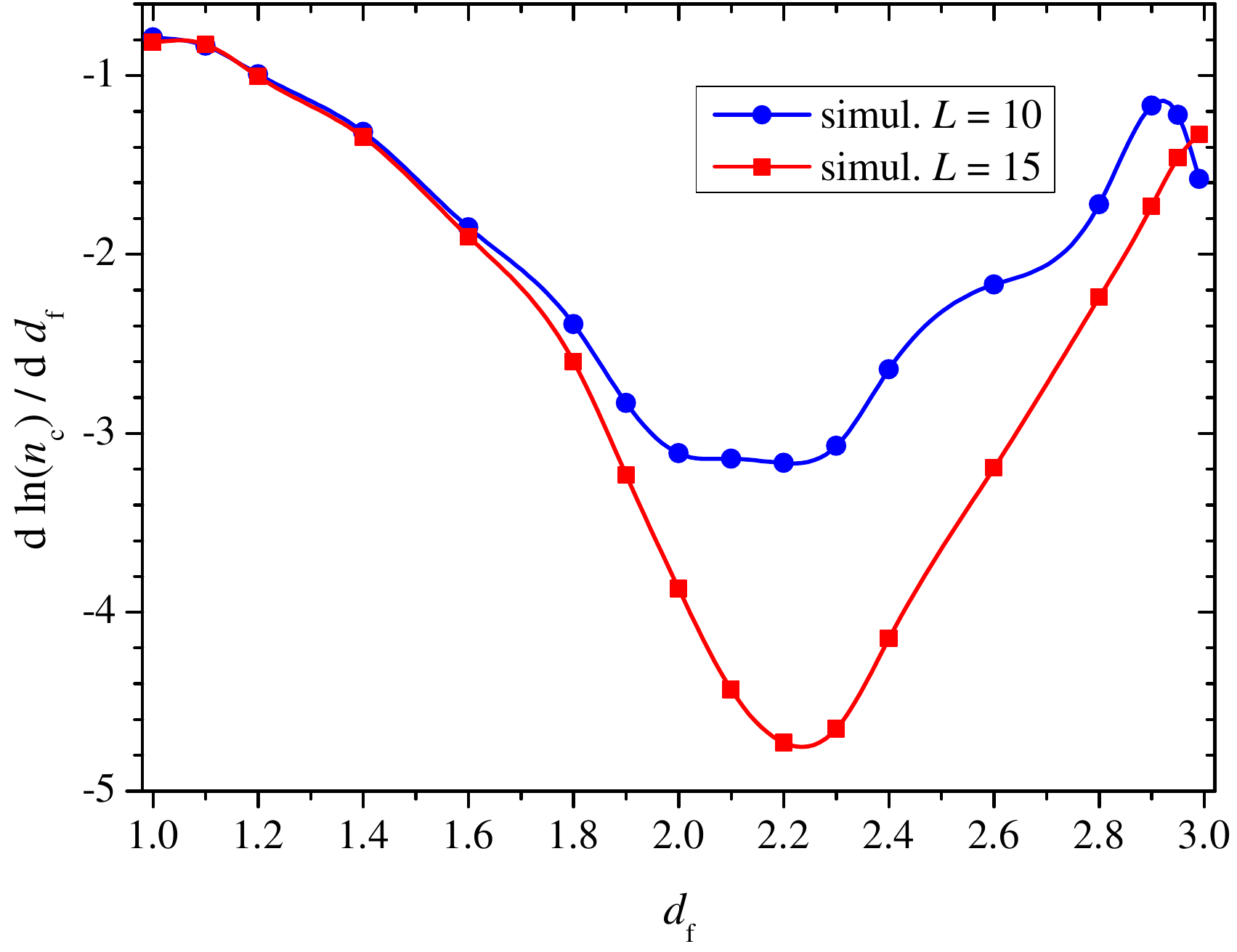}
  \caption{Logarithmic derivative of the percolation threshold with respect to the fractal dimension for two system sizes}\label{fig:d-ln-nc-f-df-L=10-15}
\end{figure}

To estimate the influence of the domain size on the results, the derivative of $\ln n_c$ with respect to the fractal dimension for both domain sizes was additionally computed. The curves in Figure~\ref{fig:d-ln-nc-f-df-L=10-15} show a minimum at $d_f \approx 2.2$. This minimum indicates a finite-size crossover: at $d_f \gtrapprox 2.2$, the characteristic interaction range between aggregates becomes comparable to the size of the simulation box. Note that this value corresponds approximately to the upper range of fractal dimensions presented in the Table~\ref{tab:fd}. Thus, for modeling typical fractal aggregates, the introduction of a cutoff radius into the model does not appear to be critically necessary.

\begin{figure}[!htbp]
  \centering
  \includegraphics[width=\columnwidth]{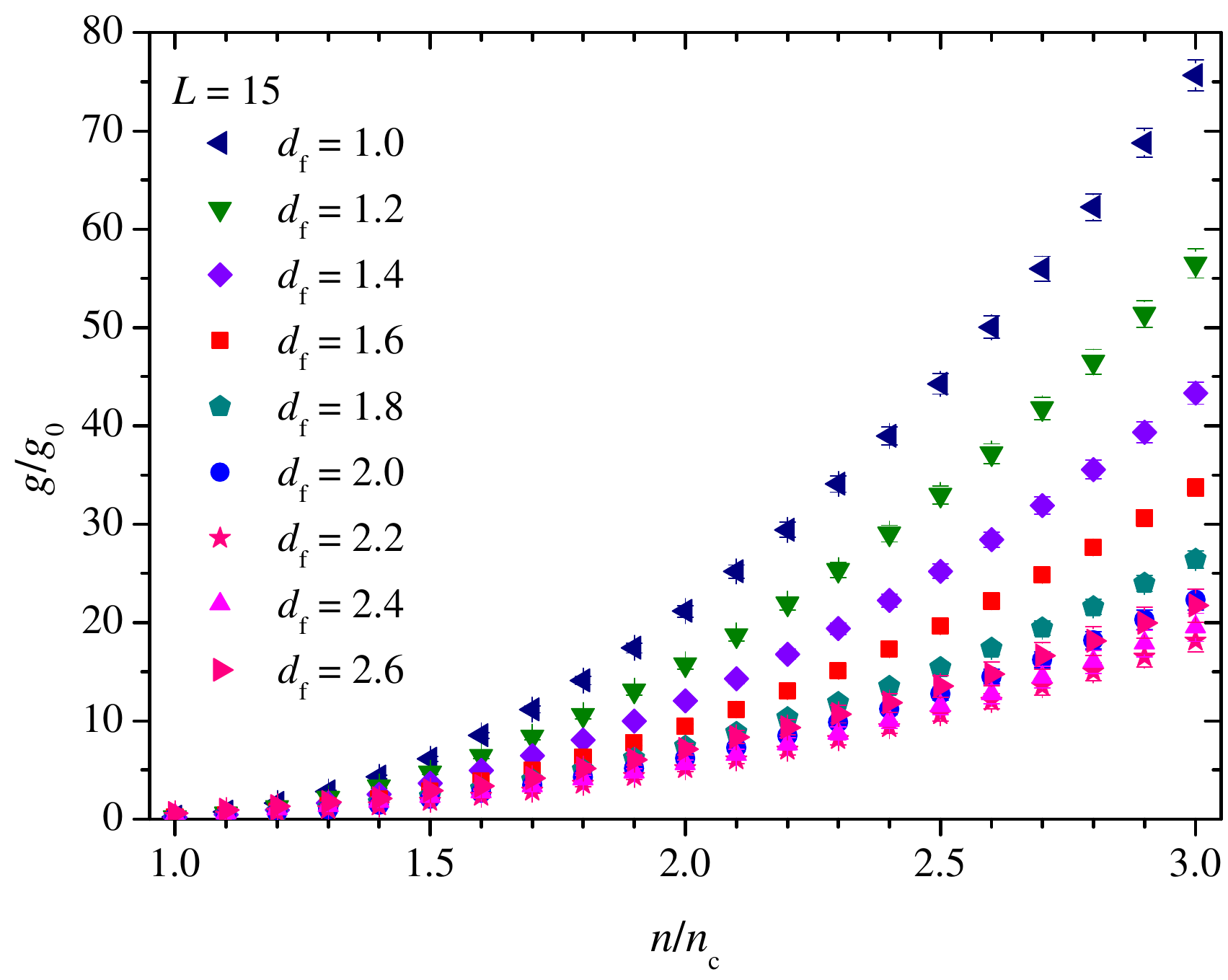}
  \caption{Electrical conductivity as a function of concentration for various fractal dimensions under random placement of aggregates}\label{fig:conductivity}
\end{figure}

Figure~\ref{fig:conductivity} shows the electrical conductivity as a function of concentration for various fractal dimensions, obtained by direct calculation for random placement of aggregates.

\begin{figure}[!htbp]
  \centering
  \includegraphics[width=\columnwidth]{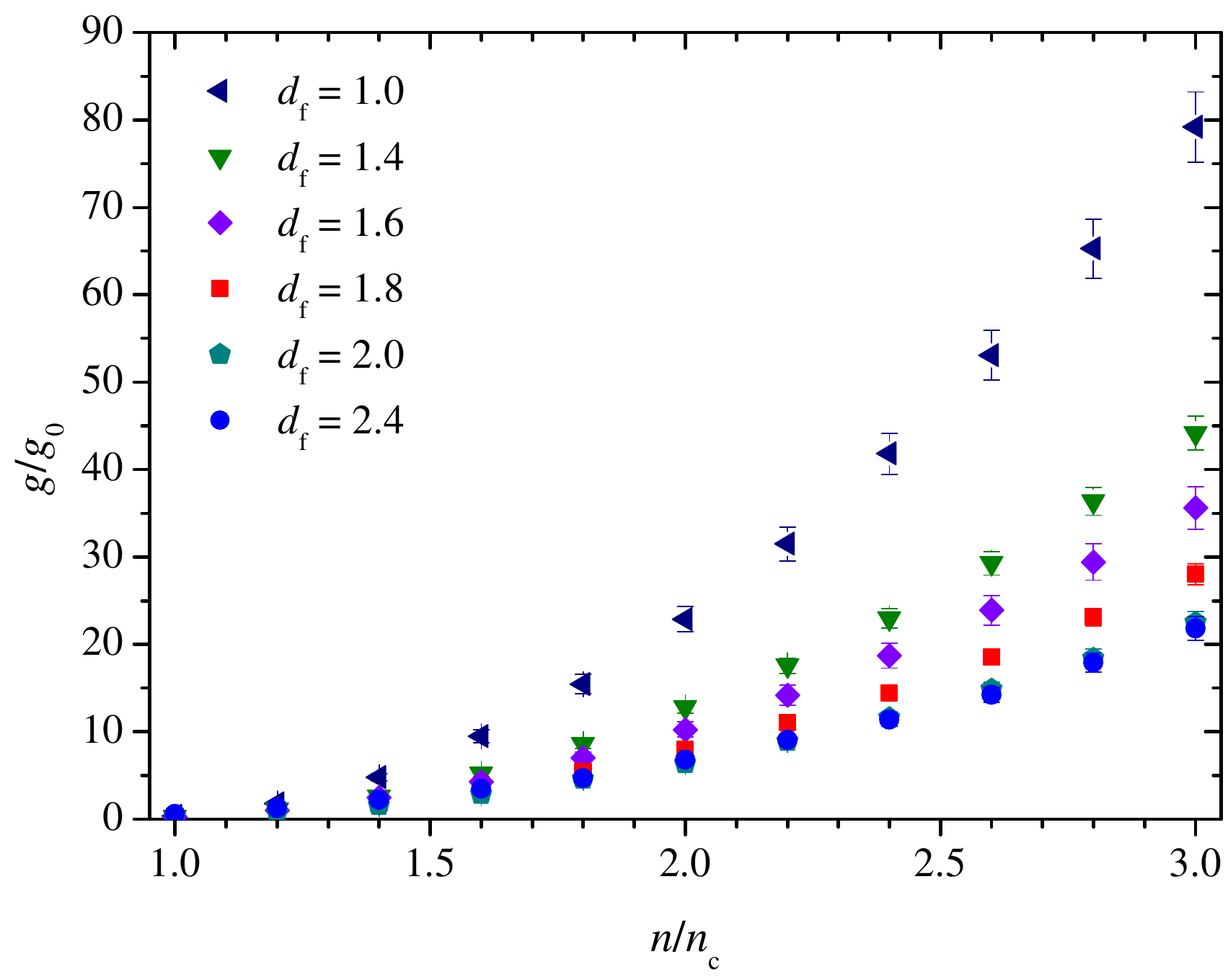}
  \caption{Electrical conductivity as a function of concentration for various fractal dimensions under effective repulsion between aggregates}\label{fig:conductivity-repulsion}
\end{figure}

Figure~\ref{fig:conductivity-repulsion} shows the electrical conductivity as a function of concentration for various fractal dimensions, obtained by direct calculation for effective repulsion between aggregates.

\section{Discussion\label{sec:conclusion}}

A minimal probabilistic percolation model on a random geometric graph with probabilistic edges has been developed, in which the bond probability is given by Eq.~\eqref{eq:pij}. The model contains only one dimensionless structural parameter, the fractal dimension $d_f$, so it is simple to study and modify.

The minimum density between aggregates is used as a single characteristic quantity. In the case of a deterministic bond-formation rule and independent placement of aggregates, the model reduces to the classical continuum percolation problem for penetrable spheres.

In continuum percolation, classical reference models are fully penetrable spheres and penetrable concentric shells~\cite{Torquato1983,Sevick1988}. In these models, however, the interaction is usually specified deterministically---as a hard core plus a penetrable shell---whereas in the present work both placement and connectivity are governed by the same probabilistic characteristic.

The proposed construction is related to the random connection model, random geometric graphs (RGGs), continuum percolation of penetrable spheres, Gibbs point processes, and colloidal aggregation models.
A distinctive feature of the model is that this single quantity determines the probability of bond formation, the conductance of an existing bond, and the probability of placing new aggregates.
In the general probabilistic formulation, the model represents a broader class of random graphs in which the bond probability is given by Eq.~\eqref{eq:pij}.

Several directions for modifying the model are apparent. Since in the current version the adopted density profile is unbounded and the aggregates therefore have infinite mass, one can introduce a cutoff radius or an aggregate mass, which would lead to an additional characteristic length. However, since the behavior of the one-parameter model has already been studied, all additional effects can be associated with the newly introduced parameter alone, which substantially simplifies the analysis. Thus, the complexity of the model increases in a controlled manner and makes it possible to study the influence of new parameters separately. A cutoff radius would also address another issue. At present, at $d_f \gtrapprox 2.2$, finite-size effects become noticeable because the bond probability decreases slowly with distance. It can be expected that a cutoff radius will reduce these finite-size effects. A cutoff radius can be incorporated into the model without adding a new parameter, but rather by introducing an additional assumption. Let the radius, $R_\text{cutoff}$, of gyration of the fractal aggregate be equal to unity. Using the relationship between the radius of gyration, $R_g$, and the cutoff radius
\begin{equation}\label{eq:Rg-vs-Rcutoff}
R_g = R_\text{cutoff}\sqrt{\frac{d_f}{d_f +2}}
\end{equation}
(see, e.g.,~\cite{Chatterjee2022}), we have
\begin{equation}\label{eq:Rcutoff}
R_\text{cutoff} = \sqrt{\frac{d_f +2}{d_f}}.
\end{equation}
Thus, the cutoff radius is determined solely by the fractal dimension. It can be expected that the introduction of a cutoff radius will not have a significant effect on the model's behavior when $1 \leqslant d_f \lessapprox 2.2$; however, for $2.2 \lessapprox d_f < 3$, it will cause the model's behavior to align more closely with theoretical estimates derived from the MFA, specifically, the minimum shown in Fig.~\ref{fig:d-ln-nc-f-df-L=10-15} is expected to disappear.

It is clear that a single-parameter model cannot claim to provide quantitative predictions of the behavior of real-world systems. However, the properties of such a minimal model can be easily studied, and it can serve as a foundation for the controlled introduction of additional parameters. Its connection to other well-studied models is also evident.

\acknowledgments During the preparation of this manuscript, the AI tool DeepSeek was used to assist in verifying the mathematical derivations, preparing MATLAB scripts, and improving the consistency, clarity, grammar, and style of the text. The author reviewed, validated, and critically assessed all AI-assisted outputs and takes full responsibility for the content of the manuscript.

\bibliographystyle{plain}
\bibliography{references}

\end{document}